\documentclass[pdflatex,sn-mathphys-num]{sn-jnl}

\usepackage{graphicx}%
\usepackage{multirow}%
\usepackage{amsmath,amssymb,amsfonts}%
\usepackage{amsthm}%
\usepackage{mathrsfs}%
\usepackage[title]{appendix}%
\usepackage{xcolor}%
\usepackage{textcomp}%
\usepackage{manyfoot}%
\usepackage{booktabs}%
\usepackage{algorithm}%
\usepackage{algorithmicx}%
\usepackage{algpseudocode}%
\usepackage{listings}%
\usepackage{xcolor}

\theoremstyle{thmstyleone}%
\theoremstyle{thmstyletwo}%

\theoremstyle{thmstylethree}%

\begin{document}

\title[Article Title]{Broadband Acoustic Transducer 
on a Fabric Substrate}


\author{\fnm{Tong} \sur{Dang}}\email{tongdang@mit.edu}

\author{\fnm{Mark} \sur{Rau}}\email{mrau@mit.edu}

\author*{\fnm{Jeffrey H.} \sur{Lang}\textsuperscript{*}}\email{lang@mit.edu}

\author*{\fnm{Vladimir} \sur{Bulović}\textsuperscript{*}}\email{bulovic@mit.edu}

\affil{\orgdiv{Department of Electrical Engineering and Computer Science}, \orgname{Massachusetts  Institute of Technology}, \orgaddress{\city{Cambridge}, \postcode{02139}, \state{MA}, \country{USA}}}




\abstract{We demonstrate a mechanically flexible acoustic transducer comprised of a piezoelectric polyvinylidene fluoride (PVDF) film laminated onto Dyneema composite fabric, forming a paper-thin, fabric-like device of $100~\mathrm{cm}^2$ in area, which operates effectively as both a loudspeaker and a microphone across the audible and ultrasonic frequencies. In contrast to thin-film speakers demonstrated to date, which optimize performance by focusing almost exclusively on engineering the active piezoelectric layer itself, here we show that comparable or superior performance can be obtained without any modification to the piezoelectric component, but by instead engineering the passive supporting substrate. This substrate-centric design suggests a simple and rapidly scalable route to producing large-area, lightweight acoustic devices for wearable electronics, soft robotics, and immersive audio.}




\maketitle

\section*{Introduction}\label{sec1}

The continued expansion of smart home systems, Internet of Things networks, and non-intrusive environmental monitoring applications~\cite{rafaely2022spatial, harma2004augmented, huang2025advances}, has created a growing demand for acoustic transducers that are compact, energy-efficient, low-cost, and capable of bidirectional operation. Conventional loudspeaker and microphone pairs, while effective for traditional audio applications, are fundamentally constrained in their form factor, integration density, and power consumption, rendering them impractical for embedded deployment across distributed physical spaces. The scalability challenges of distributed acoustic systems have proven difficult to meet with bulky, rigid hardware, motivating a search for alternative transducer architectures.

\begin{figure}
\centering
\includegraphics[width=\linewidth]{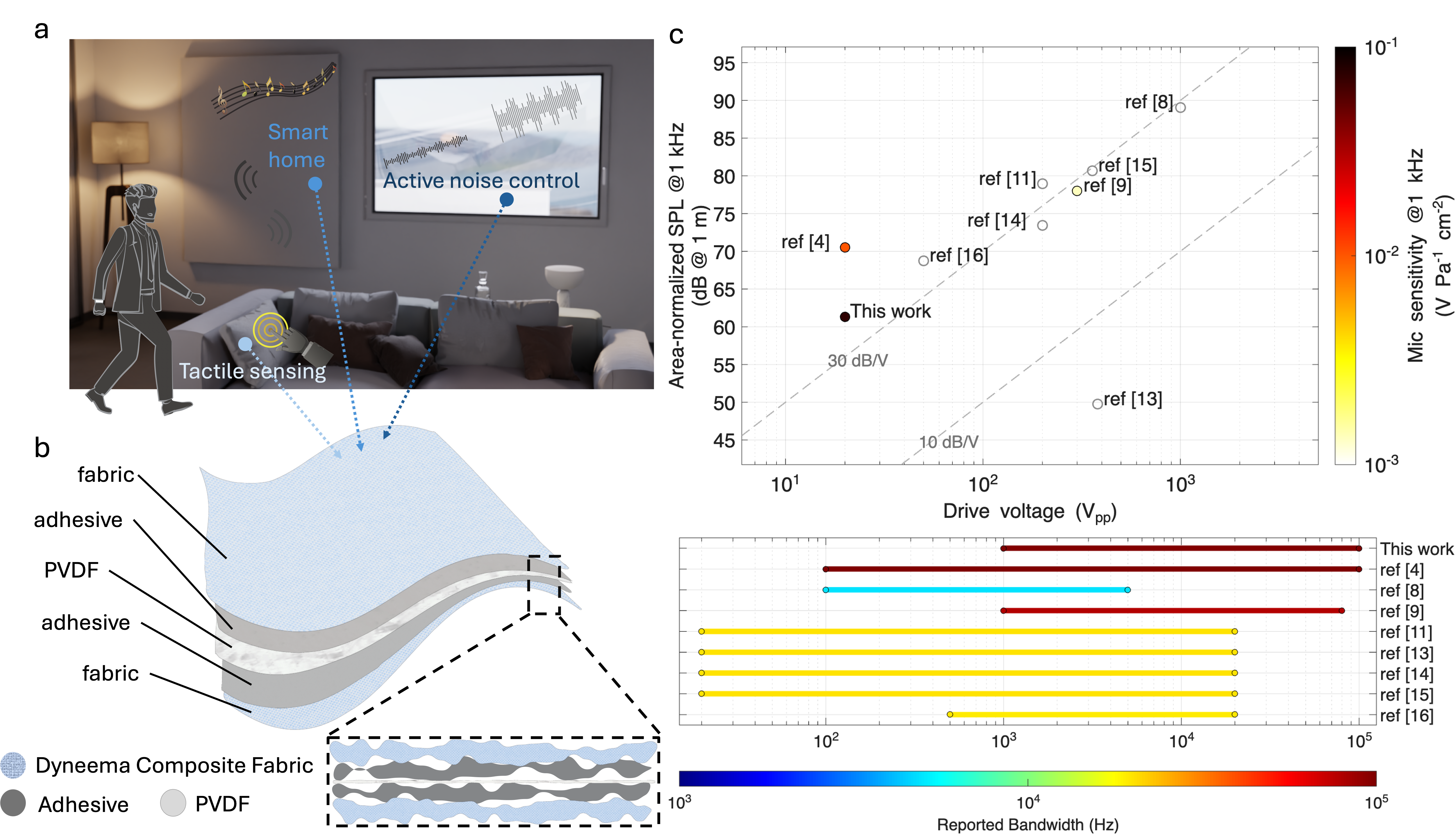}
\refstepcounter{figure}
\label{fig:fig1}
\end{figure}

Lightweight, thin, and flexible acoustic transducers~\cite{han2022versatile,dias2007acoustic,gan2019single,sugimoto2009pvdf,yang2024single,hu2024biodegradable,park2024interactive,pi2023scalable, shehzad2021flexible, yildirim2020roll} offer a promising technology format. Such systems can conform to non-planar surfaces and existing infrastructure, operate at low power, and enable non-intrusive sensing and actuation that could be deployed across smart homes and environmental monitoring applications (Figure~\ref{fig:fig1}a). However, most existing flexible transducer designs are optimized for either speaker~\cite{ko2010use, dsouza2020ferroelectret, qiu2019fully} or microphone operation~\cite{wang2021biomimetic, lang2016high}, with few demonstrating effective bidirectional capability. In addition, the loudspeaker performance of thin-film flexible devices is strongly governed by their mechanical boundary conditions, as acoustic output is directly tied to the accessible vibration modes. In particular, mounting or clamping a diaphragm-based flexible speaker can significantly suppress out-of-plane motion, leading to degraded acoustic performance and limiting their practical utility in real-world deployments. Practical voice-interface and ambient-monitoring applications require captured audio with sufficient spectral and temporal fidelity for downstream recognition tasks, which is not always demonstrated for bidirectional flexible platforms~\cite{ramadan2014review, wan2024review}. 

One strategy to recover this lost displacement in clamped systems is to decompose the large diaphragms into dense arrays of micro-structured elements, such as dome-based architectures~\cite{han2022versatile}, which redistribute constrained large-area motion into localized out-of-plane deformations. Because these smaller structures can deform more efficiently on a local scale, their collective motion can produce enhanced overall acoustic radiation with improved electromechanical efficiency. More generally, piezoelectric transducers require broken structural symmetry to produce the large out-of-plane displacements needed for strong acoustic output. This is conventionally achieved through active-layer engineering~\cite{garud2024mems}: bimorph configurations~\cite{liu2019high,xiao2016construction}, multilayer stacking with oppositely poled active layers~\cite{gaihre2011synthesis,yang2025progress}, or geometric designs such as clamped membranes and cantilevers~\cite{wang2019piezoelectric}. These approaches, however, inherently depend on modifying or patterning the active piezoelectric material itself, imposing fundamental constraints on scalability and material compatibility. For polymer-based piezoelectric materials such as polyvinylidene fluoride (PVDF) and related fluoropolymers, these constraints are further amplified. PVDF is mechanically compliant and difficult to pattern at fine length scales~\cite{elloian2020ablation}, making active-layer micro-structuring either poorly scalable or insufficiently effective at producing substantial mechanical displacement when activated. This motivates a fundamental shift in design paradigm: rather than engineering the active piezoelectric layer to break structural symmetry, in the present work we instead engineer the passive substrate to achieve the same effect. Passive substrates can be readily patterned, mechanically tuned, and fabricated at scale while remaining lightweight and compliant, all without placing any demand on the active piezoelectric material.

Motivated by this principle, we explore laminated composite fabrics as structural substrates for flexible acoustic transducers. Fabrics are inherently lightweight, flexible, and scalable, with semi-ordered weave patterns that introduce mesoscale structural heterogeneity. When fabrics are laminated to the film of a piezoelectric material, their intrinsic topography produces spatially non-uniform boundary conditions that locally release the active layer, enabling distributed out-of-plane motion without explicit patterning of the piezoelectric material (Fig.~\ref{fig:fig1}b). The substrate itself thus defines an array of effective vibration units. The resulting device achieves substantial sound pressure output at low drive voltages while remaining extremely thin, low-density, and broadband (Fig.~\ref{fig:fig1}c). It is thus well suited for large-area, conformal acoustic interfaces as might be used in the next generation of technologies for human–machine interactions~\cite{ramadan2014review}.

\section*{Results}\label{sec2}
\subsection*{Device Concept and Preparation}
\begin{figure}
\centering
\includegraphics[width=\linewidth]{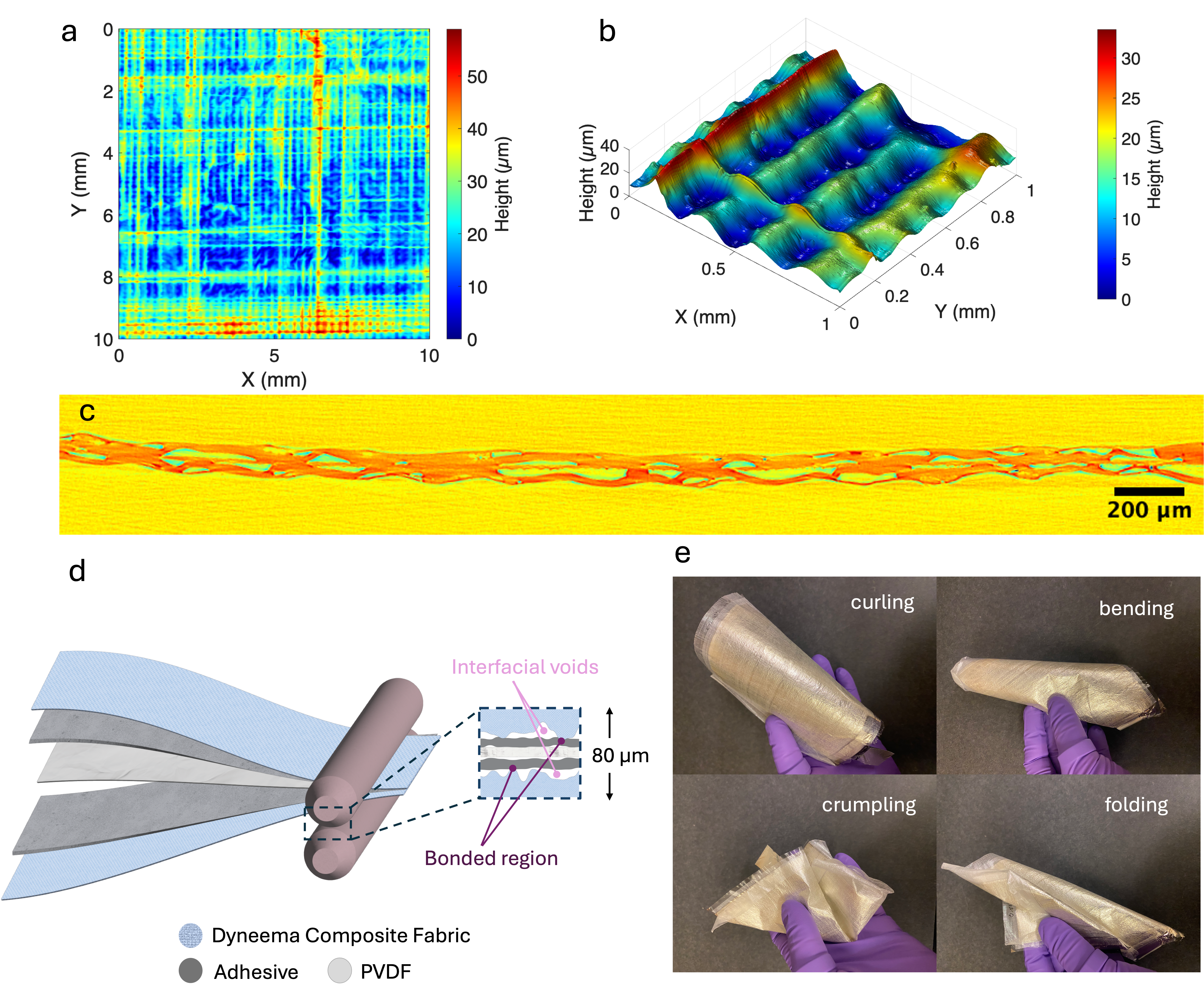}
\refstepcounter{figure}
\label{fig:fig2}
\end{figure}

The flexible acoustic transducer consists of an active piezoelectric layer (PVDF) sandwiched between two Dyneema composite fabric layers and laminated using a pressure-sensitive adhesive (PSA). The Dyneema fabric, composed of aligned high-strength fibers in a laminated architecture, exhibits an inherent woven surface topology. Surface profilometry over a $10 \times 10~\mathrm{mm}^2$ region, shown in Fig.~\ref{fig:fig2}a, reveals a spatially recurring, quasi-periodic substrate topology across the measured field. A representative higher-resolution measurement over $1 \times 1~\mathrm{mm}^2$ shown in Fig.~\ref{fig:fig2}b resolves an in-plane pitch of approximately $200~\mu\mathrm{m}$ and an out-of-plane height variation of approximately $30~\mu\mathrm{m}$. These mesoscale topographical features persist after lamination (Fig.~\ref{fig:fig2}c) and play a critical role in defining the mechanical boundary conditions of the multilayer stack.

During the roll-to-roll lamination process (Fig.~\ref{fig:fig2}d), these spatial surface undulations produce a non-uniform pressure distribution across the interface. Consequently, some regions of the fabric form conformal contact with the PVDF layer, whereas others remain partially separated. This heterogeneous contact pattern gives rise to distributed interfacial voids between the PVDF, PSA, and fabric layers. The substrate topography, fabric mechanical stiffness, and PSA bonding collectively determine the distribution of bonded and non-contact regions within the laminate. This heterogeneous interfacial support establishes the lateral dimensions and mechanical boundary conditions of locally unsupported portions of the PVDF, thereby influencing their electromechanical deformation and resonance behavior. The pre-bond substrate topography and post-lamination interfacial void structure are characterized in Supplementary Text 3 (Figs. S1-S3) and Supplementary Text 4 (Fig. S4), respectively, while simplified modeling of mechanically active regions in Supplementary Text 5 (Figs. S5–S7) examines how effective unsupported dimensions and adhesive-contact configurations influence the local electromechanical response.

To directly visualize and quantify these features, X-ray microscopy (XRM) was performed on cross-sections of the fabricated devices (Fig.~\ref{fig:fig2}c). The reconstructed volumes reveal interfacial voids with characteristic lateral dimensions ranging from approximately $50$ to $1000~\mu\mathrm{m}$ (see the detailed analysis in the Supplementary Information). These voids produce spatially varying mechanical support within the laminate and can generate local through-thickness asymmetry in the bonded structure. Under electrical excitation, this asymmetric support allows in-plane piezoelectric strain in the PVDF layer to produce enhanced out-of-plane deformation. This mechanism provides a scalable pathway for inducing bending-dominated actuation in otherwise planar piezoelectric films.

Despite its structural complexity, the device remains ultra-lightweight and flexible, with a total thickness of approximately $80~\mu\mathrm{m}$ and an areal density of $81~\mathrm{g/m}^2$. The Dyneema fabric imparts exceptional mechanical robustness, including high resistance to tearing and delamination under repeated deformation. The device can accordingly be freely bent, twisted, and crumpled while maintaining structural integrity and recovering its original form (Fig.~\ref{fig:fig2}e).

\subsection*{Textile Topology Enables Localized Free-Vibration Modes}

The structural asymmetries have direct consequences for the dynamic mechanical response of the device. To spatially map the resulting vibration distribution, laser Doppler vibrometry (LDV) measurements were performed on samples over a $1 \times 1~\mathrm{cm}^2$ region. The samples were rigidly secured to an $x$–$y$ translation stage with double-sided tape covering the sample area and sampled over the mapping area in 1 mm steps. This configuration ensures that the measured surface velocity primarily arises from locally induced structural asymmetries, rather than global substrate motion.

\begin{figure}[p]
\centering
\includegraphics[width=0.75\linewidth]{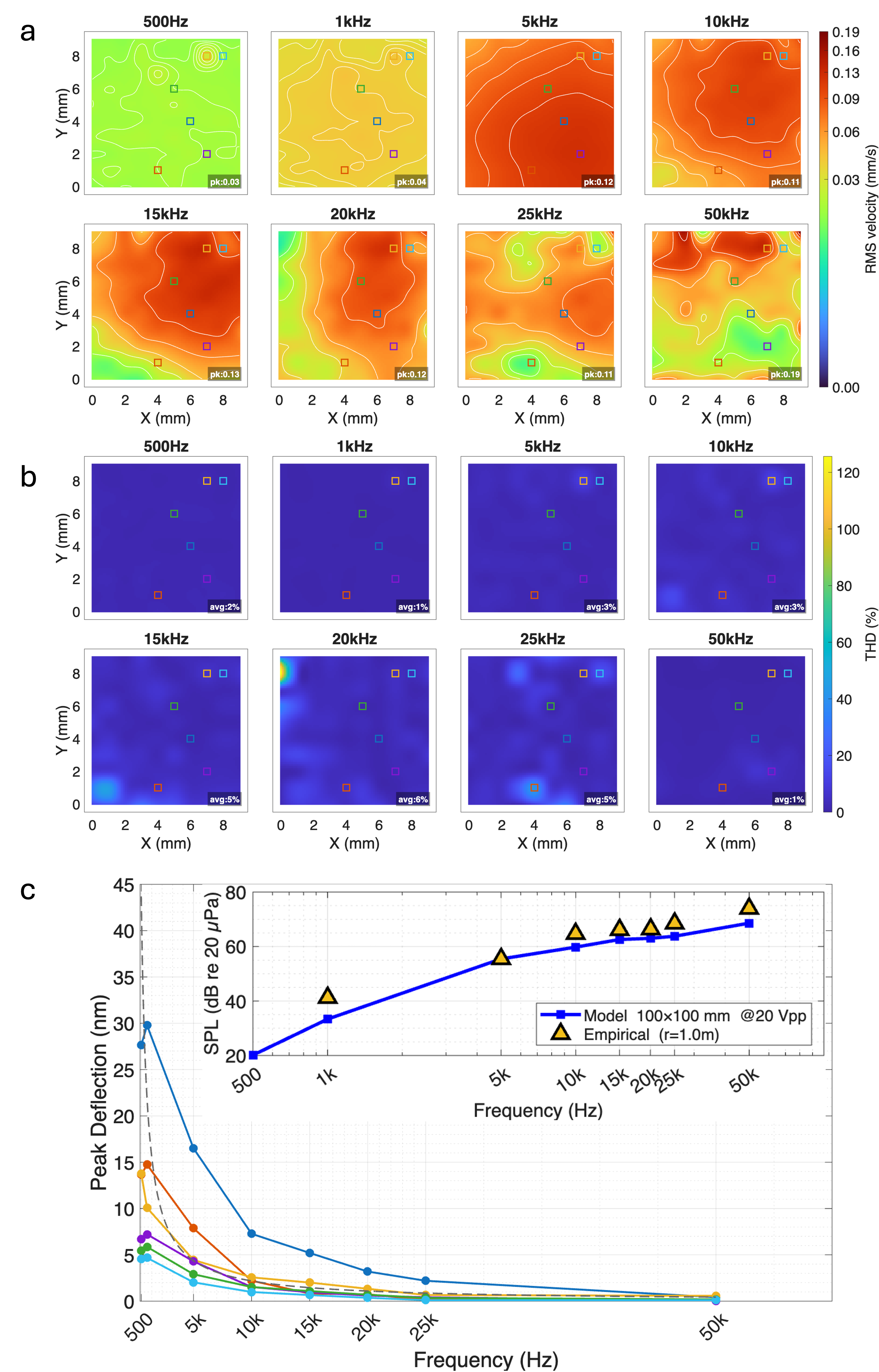}
\refstepcounter{figure}
\label{fig:fig3}
\end{figure}

A sinusoidal excitation of $10~\mathrm{V_{pp}}$ was applied, and the resulting out-of-plane surface velocity was measured at discrete frequencies of 0.5, 1, 5, 10, 15, 20, 25 and 50 kHz with LDV. The resulting velocity maps reveal spatially distributed regions of out-of-plane motion within the active piezoelectric layer, arising from heterogeneous substrate support. We refer to these localized mechanically active regions as quasi-independent ``micro-radiators''(Fig.~\ref{fig:fig3}a). Comparison with a PET-supported control under identical excitation and measurement conditions further shows stronger periodic out-of-plane motion in the fabric-supported device (Fig.~S8). Phase mapping (Fig.~S9) additionally shows that these localized domains remain predominantly in phase despite their spatially non-uniform displacement amplitudes, supporting coherent acoustic radiation across the device.

The millimeter-scale variations in vibration amplitude observed by LDV are consistent with heterogeneous interfacial support arising from the substrate topography and interfacial voids characterized by profilometry and XRM. Because the laminate remains continuous, neighboring voids may collectively influence the local vibration, allowing an effective micro-radiator to extend beyond an individual void. The structural and vibration measurements were not spatially co-registered, so a one-to-one correspondence between individual voids and micro-radiators is not established. Across the measured band, the device shows no resonant peaks in deflection at any spatial location, consistent with damping in the structure and yielding a smooth, broadband mechanical response. The device also operates within its linear regime throughout this range, as reflected in the low total harmonic distortion (Fig.~\ref{fig:fig3}b), computed via FFT using the first ten harmonics at each spatial location: mean THD remains below 5\%, with the majority of points at or below 1\%.

To further quantify the broadband response, peak out-of-plane deflection was calculated from surface velocities at six representative locations corresponding to the centers of prominent micro-radiators - defined as locations exhibiting near-maximum velocity at one or more excitation frequencies. All six locations exhibit consistent frequency responses with no dominant resonance and a gradual amplitude roll-off across the measured range (Fig.~\ref{fig:fig3}c), confirming broadband operation.

This behavior contrasts with conventional piezoelectric transducers, in which radiator size dictates a trade-off between bandwidth and output: smaller elements extend bandwidth at the expense of displacement, while larger elements increase output but reduce bandwidth and raise distortion~\cite{han2022versatile, papadakis2026dimension}. The distributed array circumvents this trade-off — the broad size distribution and structural damping together broaden the effective bandwidth while maintaining sufficient radiation amplitude, with peak surface velocities ranging from $\sim 0.12~\mathrm{mm/s}$ at 5~kHz to $\sim 0.19~\mathrm{mm/s}$ at 50~kHz.






To estimate the far-field acoustic output, the measured surface velocity map was used as input to a discrete Rayleigh integral in which each grid cell is treated as an independent monopole radiator exciting pressure wave $\tilde{p}_{ij}$ such that

\begin{equation}
\tilde{p}_{ij} = \frac{\omega \rho \, v_{ij} \, \delta A}{4\pi} \cdot \frac{e^{j(\varphi_{ij} - k r_{ij})}}{r_{ij}},
\end{equation}
where $\omega$ is the angular frequency, $\rho$ is the air density, $v_{ij}$ is the RMS surface velocity at cell $(i,j)$, $\delta A = \delta x^2$ is the cell area, $\varphi_{ij}$ is the measured phase relative to the drive reference, $k = \omega / c$ is the acoustic wavenumber, and $r_{ij}$ is the distance from cell $(i,j)$ to the field point.

The on-axis sound pressure level at distance $r = 1~\mathrm{m}$ can then be obtained by coherent summation over all $10 \times 10$ grid cells,

\begin{equation}
L_p = 20 \log_{10} \frac{\left| \sum_{i,j} \tilde{p}_{ij} \right|}{p_0},
\quad p_0 = 20~\mu\mathrm{Pa}.
\end{equation}

To extrapolate to a larger device area and a target drive voltage, the patch is repeated $k_{\text{tiles}} \times k_{\text{tiles}}$ times. The patch pressure is then scaled as
\begin{equation}
p_{\text{scaled}} = 2 \times \left| \sum_{m=1}^{k_{\text{tiles}}}
\sum_{n=1}^{k_{\text{tiles}}} \sum_{i,j} p_{ij}^{(m,n)} \right|
\times \left( \frac{V_{\text{target}}}{V_{\text{ref}}} \right).
\end{equation}

Here, $p_{ij}^{(m,n)}$ is $\tilde{p}_{ij}$ evaluated at the position of cell $(i,j)$ in tile $(m,n)$, with all cells assumed to vibrate in phase, and $k_{\mathrm{tiles}}$ is the number of patch repetitions per axis. The factor of 2 accounts for the baffled radiation condition used in the acoustic measurements described below, with sound radiated into the forward hemisphere.

The model is compared against direct SPL measurements for a $10 \times 10~\mathrm{cm}^2$ sample under $20~\mathrm{V_{pp}}$ excitation (Fig.~\ref{fig:fig3}c, inset). The spectral shape and frequency dependence are well reproduced across the tested range. The derived total air volume displacement from the model remains within the same order of magnitude as empirical values at all frequencies (Table S1), supporting predominantly coherent acoustic radiation from the device. Remaining discrepancies are likely associated with the limited LDV sampling region, which assumes spatial uniformity across the full device and may not capture regions of larger vibration amplitudes, as well as residual device-scale deformation modes, including substrate bending and edge-associated flexural motion arising from practical boundary-condition compliance not captured in the patch-based formulation. Overall, the distributed micro-radiator model captures the dominant acoustic radiation behavior of the device.

\subsection*{Characteristics of Sound Generation}
\begin{figure}[h!]
\centering
\includegraphics[width=\linewidth]{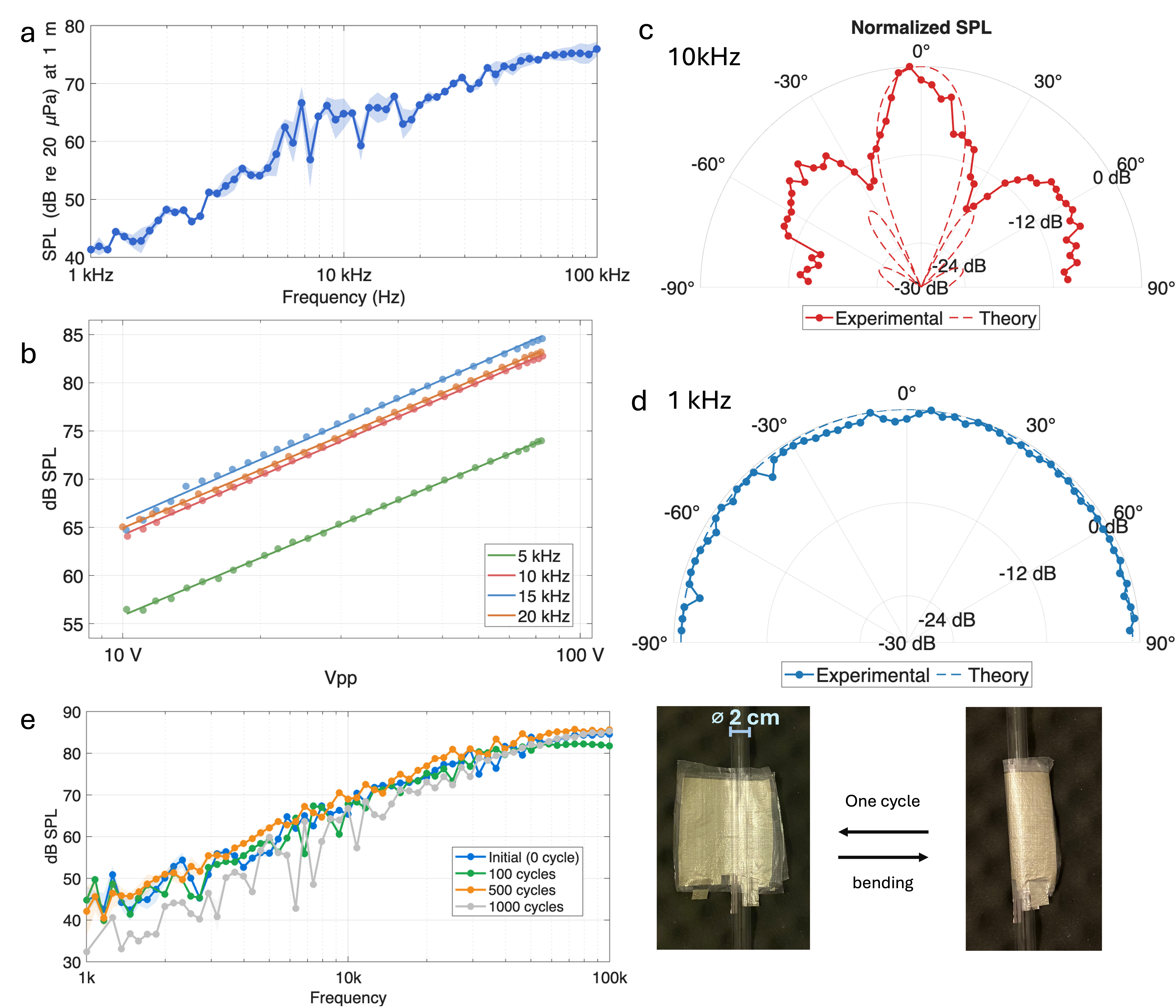}
\refstepcounter{figure}
\label{fig:fig4}
\end{figure}

Sound generation was characterized in an anechoic chamber. The frequency response of a $10 \times 10~\mathrm{cm}^2$ device, operating as a loudspeaker, was evaluated by measuring the sound pressure level (SPL) at 1~m under a sinusoidal drive voltage of 20~Vpp swept from 1~kHz to 100~kHz (Fig.~\ref{fig:fig4}a). Despite the device being fully bonded to an MDF baffle, the embedded micro-radiators continue to generate measurable acoustic output, yielding an SPL of 41.3 dB at 1~kHz, 64.8 dB at 10~kHz, and 75.9 dB at 100~kHz. The device's electrical characteristics and frequency-dependent power dissipation are provided in Fig.~S10. The corresponding measurement-chain noise spectrum under identical acquisition conditions is provided in Fig.~S11. The gradual variation in SPL across this range is consistent with the broadband displacement response characterized by LDV, confirming that the distributed resonance picture extends to the far-field acoustic output. To assess the linearity of the device, SPL was further measured as a function of drive voltage at selected frequencies (Fig.~\ref{fig:fig4}b). The SPL increases monotonically with drive voltage across all measured frequencies, confirming predictable and controllable acoustic output over the full drive range. The directivity patterns at 10~kHz and 1~kHz are shown in Fig.~\ref{fig:fig4}c-d. The measured radiation patterns of the acoustic surface mounted on a rigid flat baffle (solid curves) agree well with the theoretical predictions from the Rayleigh integral (dashed curves). At 1~kHz, the device radiates nearly uniformly across the front hemisphere, as expected when the device is smaller than the acoustic wavelength. As frequency increases, the wavelength becomes comparable to the aperture size, and interference between waves radiated from piezoelectric micro-radiators distributed across the surface produces the more directional pattern observed at 10~kHz. The remaining discrepancies, especially in the sidelobes, may reflect the greater sensitivity of these features to alignment errors, wavelength-scale measurement uncertainty at higher frequencies, and any small phase and amplitude variations among the micro-radiators. The overall close match to piston theory nonetheless indicates that, despite their varying sizes, the individual micro-radiators vibrate approximately in phase, so the device behaves as a single coherent radiator. This coherent behavior also suggests that the device can be treated as a single element of a phased array, with overall directivity tunable by adjusting the device’s lateral dimensions. To evaluate mechanical durability and robustness of the device under repeated deformation, the acoustic response was measured before bending and after 100, 500, and 1000 bending cycles around a 2-cm-diameter cylindrical mandrel. The acoustic responses measured before and after 100, 500, and 1000 bending cycles largely overlap across the measured frequency range (Fig.~\ref{fig:fig4}e), demonstrating that the device retains its broadband acoustic performance under repeated deformation.

\subsection*{Characteristics of Sound Perception}

The piezoelectric nature of PVDF enables the acoustic surface to operate reciprocally as a microphone: incident pressure induces a charge redistribution across the film, which is read out via a transimpedance amplifier as a measurable voltage signal~\cite{ramadan2014review}. Microphonic performance was characterized in an anechoic chamber, with the device suspended freely to avoid substrate-coupled interference. A calibrated reference microphone placed adjacent to the device was used to determine the incident SPL from a commercial loudspeaker driven with a sinusoidal tone swept from 20~Hz to 20~kHz.

\begin{figure}[htb]
\centering
\includegraphics[width=\linewidth]{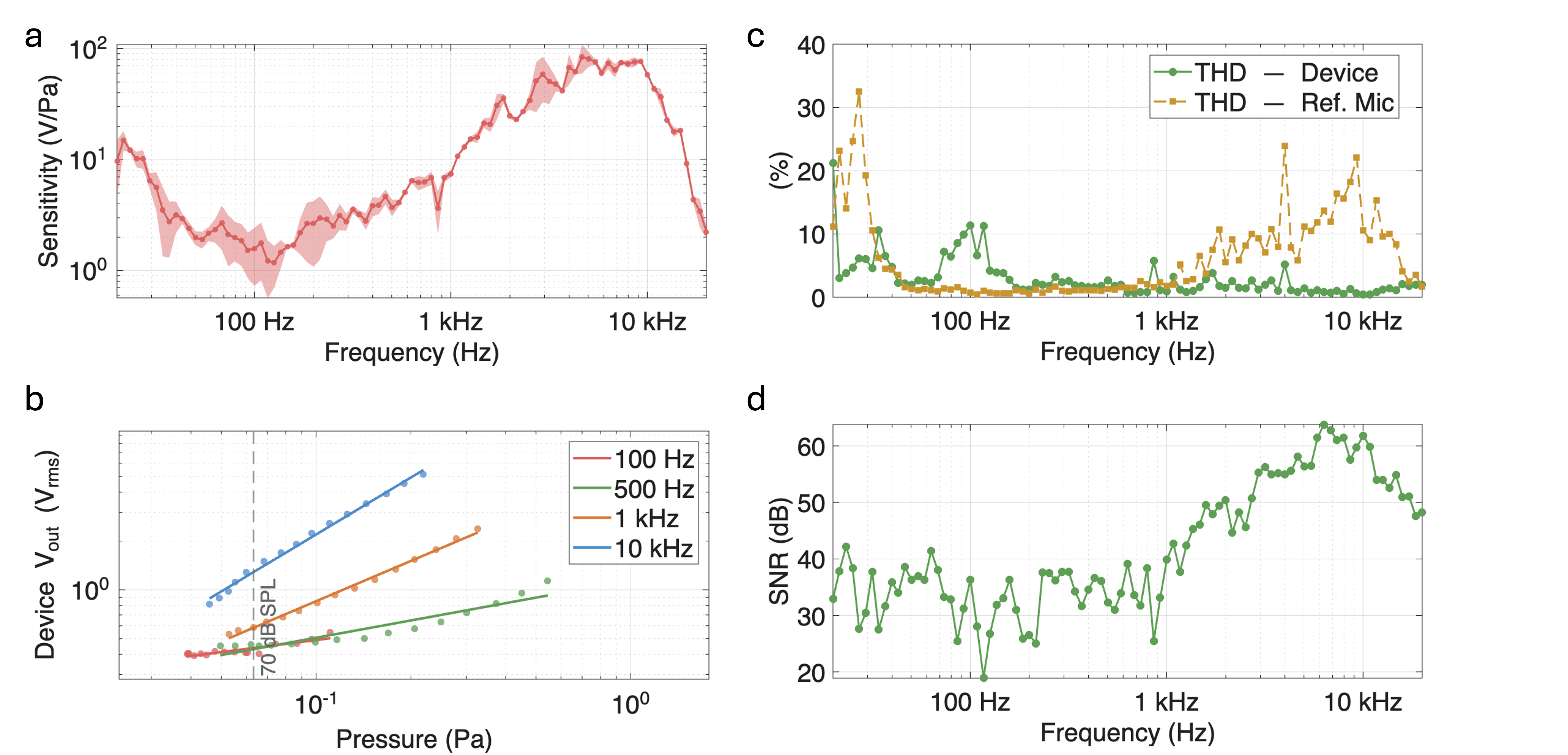}
\refstepcounter{figure}
\label{fig:fig5}
\end{figure}

The sensitivity of the device was determined as the ratio of the electrical output to the incident sound pressure across the frequency range (Fig.~\ref{fig:fig5}a), and shows a broadband response with no pronounced resonant peak, consistent with the distributed mechanical behavior described above. The device shows higher sensitivity in the 1--10~kHz range, likely reflecting the contribution of the micro-radiator structures. Simulations of mechanically active regions with characteristic radii of 100--2000~$\mu$m produce piezoelectric sensitivity resonances within the experimentally relevant frequency range using only the constitutive piezoelectric coupling of PVDF, supporting piezoelectric transduction as the dominant contribution to the measured sensitivity (Supplementary Text 5).


The voltage output of the device as a function of incident acoustic pressure at selected frequencies (100~Hz, 500~Hz, 1~kHz, and 10~kHz) is shown in Fig.~\ref{fig:fig5}b, confirming a linear pressure-to-voltage relationship across all four frequencies, with intercepts in close agreement with the sensitivity values extracted from Fig.~\ref{fig:fig5}a. The fidelity of the device was further assessed by computing the THD from the FFT of the output signal (Figure~\ref{fig:fig5}c). At low frequencies, THD is modest and slightly elevated relative to the reference microphone, likely reflecting the mechanical response of the larger radiating elements in this regime. At high frequencies, the device maintains low measured THD as its high sensitivity keeps the signal well above the acquisition noise floor, demonstrating high-fidelity sound reproduction well into the upper audible range, whereas the extracted THD of the reference microphone becomes noise-floor-limited in this regime. Figure~\ref{fig:fig5}d shows the extracted signal-to-noise ratio of the device, which remains above 20 dB across the band and reaches 50–60 dB in the kHz regime.

To demonstrate the acoustic sensing capabilities of the device, we evaluated its performance under two scenarios representative of common voice-interface and ambient-monitoring applications. In both cases, simple classical classifiers were trained on the recorded audio to evaluate whether the captured signal preserves the spectral and temporal structure required for downstream recognition tasks; full methodology is provided in the Supplementary Information.

\begin{figure}
    \centering
    \includegraphics[width=0.8\linewidth]{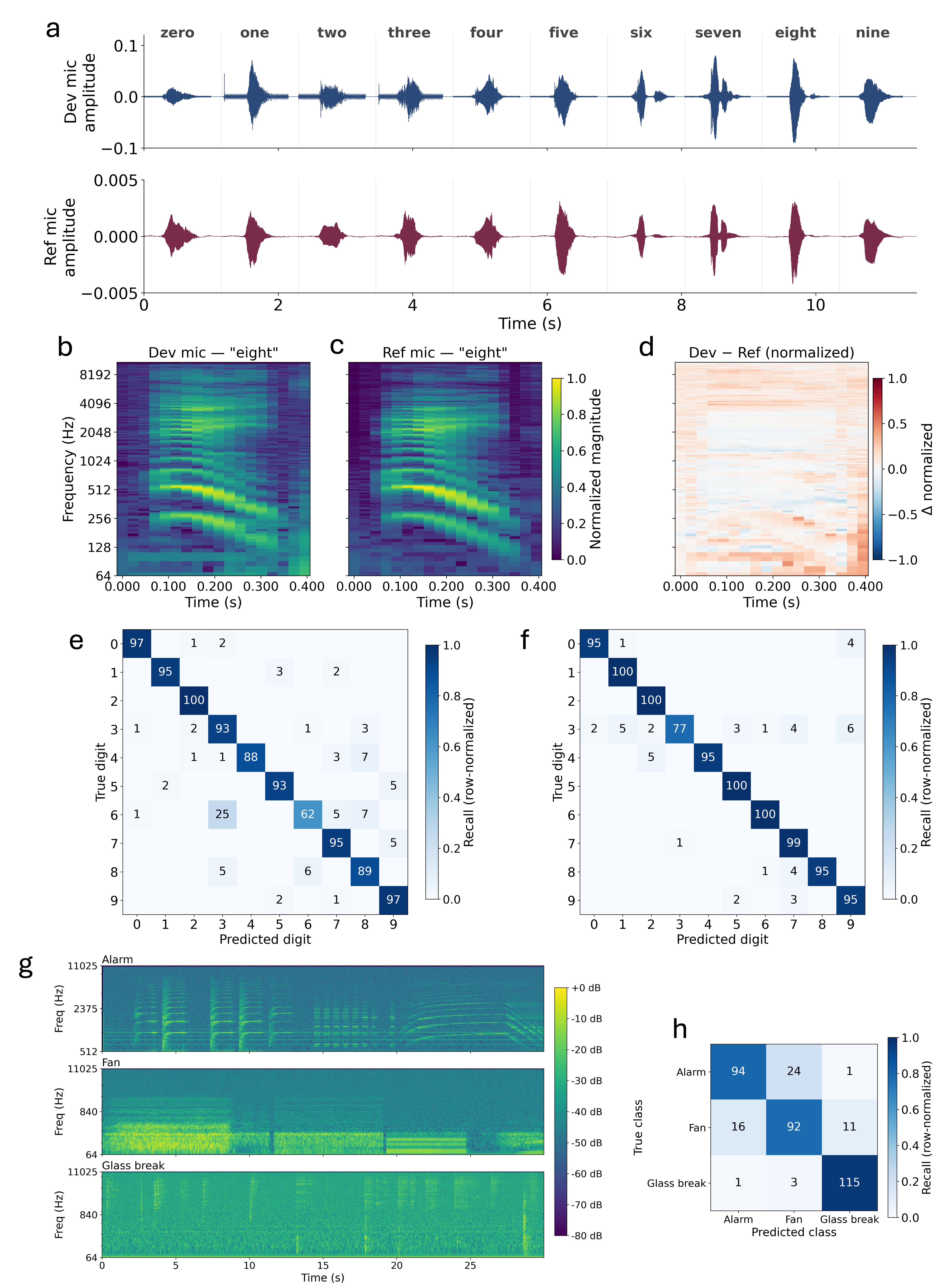}
    \refstepcounter{figure}
    \label{fig:fig6}
\end{figure}

For voice-command capability, two speakers each recorded twenty takes of the spoken digits zero through nine ($N = 200$ utterances per speaker). Figure~\ref{fig:fig6}a shows representative waveforms from the device and a co-located, calibrated GRAS reference microphone for the full digit set, demonstrating that the device captures speech content with good fidelity. Figure~\ref{fig:fig6}b--d show the corresponding spectrograms of one digit recorded by the device, the reference microphone, and their per-bin difference, with formant structure and harmonic content characteristic of voiced speech clearly resolved by both channels. Spectrograms of all recorded digits obtained using the device and the reference microphone are shown in Fig.~S12. Using a left-to-right hidden Markov model trained per digit on MFCC features~\cite{juang1991hidden}, digit recognition under four-fold cross-validation achieves $90.9\% \pm 2.2\%$ accuracy for speaker~1 (Figure~\ref{fig:fig6}e) and $95.6\% \pm 2.4\%$ for speaker~2 (Figure~\ref{fig:fig6}f) across five random seeds, corresponding to 2000 evaluations in total. Nine of ten digits are recognized with $\geq 85\%$ recall for both speakers.

For ambient-sound monitoring capability, three event classes relevant to smart-home safety applications were recorded: alarm, fan, and glass break, with one minute recorded for each class. Figure~\ref{fig:fig6}g shows representative spectrograms of the three classes, each exhibiting distinct spectral signatures. A random forest classifier~\cite{pal2005random} trained on MFCC summary statistics achieves $84.3\% \pm 3.6\%$ accuracy under five-fold cross-validation (Figure~\ref{fig:fig6}h).

Together, these results confirm that the captured audio preserves both phonetic content sufficient for keyword-level speech recognition and spectral structure sufficient for acoustic event discrimination, supporting the device's applicability to common voice-interface and ambient-monitoring use cases.

\section*{Discussion}\label{sec3}
We demonstrated an acoustically-active surface, using PVDF as a mechanically-active layer, capable of both sound generation and acoustic sensing. Sound generation is achieved through localized out-of-plane motion enabled by interfacial micro-voids introduced by the uneven substrate topography, giving rise to effective millimeter-scale micro-radiators that are acoustically active without relying on bending of the macroscopic film. This demonstration stands in contrast to conventional piezoelectric loudspeakers, which rely either on whole-diaphragm flexure or on lithographically defined microstructures, both of which impose multi-step fabrication constraints that limit scalability. The present device requires no such patterning of the active layer, and the fabrication approach is inherently scalable. The captured audio further preserves sufficient spectral and temporal fidelity to support both keyword recognition and acoustic event discrimination using standard signal processing pipelines, complementing the sound generation capability described above and confirming the device's suitability as a functional acoustic interface for smart-home, voice-interaction, and ambient-monitoring environments.

Beyond the specific structure demonstrated here, the results point to a broader design principle: the acoustic and mechanical performance of a piezoelectric device can be engineered through the passive-layer architecture as well as through the active piezoelectric layer itself. This significantly expands the available design space, which is particularly consequential for materials such as PVDF that are sensitive to thermal processing, resistant to conventional chemical etching, and mechanically delicate as free-standing films. Deliberate engineering of the passive layers therefore offers a viable route to controlling device performance without directly patterning or modifying the active material. In the present proof-of-concept device, the naturally formed interfacial morphology of the Dyneema-based laminate produces mechanically active regions with a broad distribution of dimensions and resonances, but limits deterministic control over their spatial and spectral characteristics. Future implementations could employ engineered textile architectures, additive manufacturing, patterned adhesives, or microfabricated surface topographies to define these regions more precisely, enabling either targeted resonances or prescribed broadband responses with improved reproducibility. Notably, even without such deliberate passive-layer design, and using only commercially available composite fabric without custom substrate processing, the present device achieves broadband sound generation and high-fidelity acoustic sensing. It outperforms previously reported devices across several key metrics while remaining simple and low-cost to fabricate. These attributes, combined with the inherent conformability of the PVDF film, position this platform as a strong candidate for emerging applications in smart acoustic surfaces, vehicle-cabin monitoring, and distributed sensing in smart-home environments.

\section*{Methods}
\subsection*{Device fabrication}

A commercially manufactured
$12~\mu\mathrm{m}$-thick, pre-poled, uniaxially oriented PVDF film (PVDF-P0012T, PolyK Technologies) was used as the active piezoelectric layer. The manufacturer specifies a $d_{31}>28~\mathrm{pC\,N^{-1}}$. 50~nm thick silver (Ag) electrodes were deposited on both sides of the film using thermal evaporation. The $50~\mathrm{nm}$-thick Ag electrodes exhibited a measured sheet resistance of $0.96\pm0.045~\Omega/\square$, measured using a Jandel RM3-AR four-point probe with test currents of 10~mA at five different locations. ARclear\textsuperscript{\textregistered} 42005 (Adhesive Research, Inc.) was used as the adhesive layer, and 0.51~oz Dyneema\textsuperscript{\textregistered} composite fabric was used as the substrate. The ARclear 42005 silicone PSA has a nominal thickness of $12.7~\mu\mathrm{m}$ and manufacturer-reported 180$^\circ$ peel adhesion values of $15~\mathrm{N}/25.4~\mathrm{mm}$ on glass and $7.5~\mathrm{N}/25.4~\mathrm{mm}$ on polycarbonate, measured according to ASTM D3330~\cite{ARclear42005}. All layers were laminated sequentially using a laminator at 70~\textdegree C.
Device fabrication did not include mechanical stretching, repoling, or thermal annealing intended to modify the crystalline phase, molecular orientation, or polarization state of the PVDF.


\subsection*{Surface profilometry}

Surface topography of the Dyneema composite fabric was characterized using a Bruker Dektak DXT-A stylus profilometer. A $10 \times 10~\mathrm{mm^2}$ region was measured using 200 parallel line scans, corresponding to an interline spacing of approximately 50~µm. Each line spanned 10~mm and was acquired over 30~s. Nine higher-resolution measurements were subsequently acquired over spatially distributed $1 \times 1~\mathrm{mm^2}$ regions using 100 parallel line scans per region, corresponding to an interline spacing of approximately 10~µm. A stylus force of 2~mg was used for all measurements to maintain consistent contact while minimizing deformation of the fabric surface. The line-scan data were assembled into two-dimensional height maps to evaluate the large-area recurrence of the substrate topology and quantify the dimensions and planar distribution of local topographic features.

\subsection*{Laser Doppler vibrometry}
Out-of-plane surface velocity was measured using a Polytec VibroFlex laser Doppler vibrometer. Samples were secured onto a rigid glass substrate and mounted on an $x$--$y$ translation stage, as illustrated in Fig.~S13. Measurements were performed over a $10 \times 10~\mathrm{mm^2}$ region located away from sample edges using a $10 \times 10$ raster grid.

Devices were driven by Agilent 33220A function generator with a 10~V$_\mathrm{pp}$ sinusoidal excitation at discrete frequencies of 500~Hz, 1, 5, 10, 15, 20, 25, and 50~kHz. The LDV signal was recorded using an oscilloscope, with the input drive simultaneously monitored as a phase reference. A 250~Hz high-pass filter was applied to suppress low-frequency noise. At each spatial location, 10 steady-state cycles were acquired for each excitation frequency.

\subsection*{X-ray microscopy}

A $1 \times 1~\mathrm{cm^2}$ specimen was sectioned from samples prepared as described in the device fabrication section and mounted on a sample holder between the X-ray source and detector. X-ray tomography was performed using a ZEISS Versa XRM 620. The system was operated at an accelerating voltage of 50~kV and a power of 4.5~W using a $4\times$ objective lens. The filter was set to air, with detector binning of 1. An exposure time of 3~s per projection was used, with a total of 2401 projections acquired for each scan. For scans along the long axis, a longer exposure time was employed to compensate for increased attenuation. Projection data were reconstructed into three-dimensional volumes using filtered back-projection implemented in Dragonfly (Object Research Systems). The reconstructed volumes had an isotropic voxel size of approximately 3~\textmu m, which was used for subsequent visualization and analysis.

\subsection*{Acoustic characterization}

Both the loudspeaker response and microphonic response of the acoustic surface were measured in an anechoic chamber setup as illustrated in Fig.~S14. The sample was bonded at the center of a $1 \times 1~\mathrm{m^2}$, 1/2-inch-thick medium-density fiberboard (MDF) baffle, which approximates an infinite reflecting plane and suppresses edge diffraction artifacts.

In the loudspeaker measurement, the sample was driven by a sinusoidal voltage signal from an Agilent 33522A function generator, amplified by a Crest Audio CA1001A power amplifier. A calibrated GRAS BF-1 free-field microphone, coupled to a GRAS 12AK power module, was positioned 1~m on-axis from the sample surface to record the radiated sound. The microphone output voltage was converted to acoustic pressure via the manufacturer-calibrated sensitivity and reported as SPL (dB re 20 µPa). To improve signal-to-noise ratio at low frequencies, the 1--5~kHz range was additionally measured at 30~cm and stitched to the 1~m sweep using a measured offset between the two distances in their overlap band, which agreed with the inverse-square prediction to within 2~dB. The applied drive voltage and microphone output were simultaneously acquired using a Tektronix TDS 2014B oscilloscope over 100 consecutive cycles. Signal amplitudes were extracted via FFT and sine fitting to determine the actual drive voltage and to compute the acoustic pressure from the calibrated microphone sensitivity.

In the microphone measurement, the device under test and the GRAS reference microphone were positioned simultaneously in front of a commercial loudspeaker driven by the function generator. The device was suspended freely to decouple it from the baffle and eliminate resonance artifacts. A transimpedance amplifier with a gain of $10^8~\mathrm{V/A}$ was used, as characterized previously in Ref.~\cite{han2022versatile}. The reference microphone output was used to determine the incident SPL and acoustic pressure, while the device output was recorded in parallel. Both signals were acquired simultaneously on the oscilloscope.

For the acoustic recognition demonstrations described in section ``Characteristics of Sound Perception", the device was directly connected to a Focusrite Scarlett 4i4 audio interface alongside the calibrated GRAS reference microphone, using a custom Python acquisition script to ensure time alignment between channels. For spoken digit recognition, two speakers each recorded twenty takes of the digits zero through nine, with simultaneous reference-microphone capture. Recordings were featurized using 13 MFCC coefficients. A left-to-right Gaussian-mixture hidden Markov model was trained per digit, and test utterances were classified by maximum log-likelihood. Performance was evaluated using four-fold cross-validation across five random seeds. For environmental sound classification, one-minute recordings were captured for three event classes: alarm, fan, and glass break. Recordings were segmented into 1~s windows, peak-normalized, and featurized by MFCC mean and standard-deviation statistics. A random forest classifier was evaluated under five-fold cross-validation. We note that while Dyneema provides a lightweight and durable substrate, these proof-of-concept demonstrations do not represent an environmentally packaged device. Application-specific deployment would require evaluation under relevant humidity conditions and, where necessary, integration of a lightweight protective coating or encapsulation layer.

\bmhead{Acknowledgements}
This work was carried out in part through the use of MIT.nano's facilities. We appreciate the technical support from Prof. Zoltan S. Spakovszky of MIT. We also thank Ruiqi Zhang of MIT ONE Lab for assistance with the spoken-digit recordings used to evaluate the device as a microphone.

\bmhead{Funding Declaration} This research did not receive funding.

\bibliography{sn-bibliography}

\medskip
\noindent\textbf{Figure 1. Concept, performance, and device architecture.}
(a) Illustration of potential applications in smart environments, including active noise control, tactile sensing, voice interaction, speaker recognition, scene classification and acoustic event detection, enabled by seamless integration of acoustic surfaces onto arbitrary substrates. Elements of conceptual illustration adapted from \cite{dellatommasa_italianflat} (CC BY). (b) Schematic illustration of the device structure. (c) Acoustic landscape of recently reported flexible loudspeakers. (top) Area-normalized sound pressure level at 1~kHz (dB re.\ 20~$\mu$Pa, scaled to 1~m assuming linear distance scaling and normalized by active area) as a function of peak-to-peak drive voltage. Dashed lines denote iso-efficiency contours of constant area-normalized sensitivity (dB\,m$^{-2}$\,V$_{\mathrm{pp}}^{-1}$), enabling comparison of device efficiency independent of operating voltage. Devices located toward the upper left exhibit higher efficiency, achieving greater area-normalized output at lower drive voltages. Marker fill color indicates reported area-normalized microphone sensitivity at 1~kHz (V\,Pa$^{-1}$\,cm$^{-2}$); these values are reported as published and reflect the system output after any in-line preamplifier, charge amplifier, or impedance buffer, so absolute values are not directly comparable across measurement chains. Hollow markers denote devices for which microphone sensitivity was not directly characterized. (bottom) Characterized operational bandwidth of each device, with color indicating the log-span of the reported frequency range.

\medskip
\noindent\textbf{Figure 2. Physical and structural characterization of the fabric speaker device.} (a) Two-dimensional surface profilometry map of the Dyneema fabric over a $10 \times 10~\mathrm{mm}^2$ region, showing spatially recurring, quasi-periodic topographical features. (b) Higher-resolution three-dimensional surface profile over a representative $1 \times 1~\mathrm{mm}^2$ region. (c) X-ray microscopy (XRM) reconstruction of a cross-section of the laminated stack, revealing distributed interlayer voids. (d) Schematic illustration of the roll-to-roll lamination process, highlighting the formation of interfacial voids and bonded regions from non-uniform contact. (e) Photograph of the fabricated device demonstrating mechanical flexibility, including curling, bending, crumpling, and folding.

\medskip
\noindent\textbf{Figure 3. Vibrational response of surface-topology induced micro-radiators.} (a) LDV surface velocity map showing spatially distributed micro-radiators arising from structural asymmetry. (b) Corresponding total harmonic distortion (THD) map, demonstrating low distortion across the active area. The map is interpolated onto a grid with 4× higher spatial sampling density for visualization. (c) Frequency response of peak out-of-plane deflection at six representative locations (color-coded to (a,b)), showing broadband behavior without dominant resonances. Dashed curve shows 1/f, representing flat velocity response. Inset: Comparison between SPL estimated from the Rayleigh integral model and experimentally measured SPL under identical excitation conditions.

\medskip
\noindent\textbf{Figure 4. Sound generation characterization of the fabric speaker device.}  (a) Sound pressure level as a function of frequency over the range 1~kHz to 100~kHz, measured for a $10 \times 10~\mathrm{cm}^2$ sample. Shaded region denotes 1 standard deviation across three sets of measurements. (b) Sound pressure level as a function of drive voltage at discrete frequencies (5, 10, 15, and 20~kHz), demonstrating voltage-dependent acoustic output across the tested frequency range. (c)-(d) Measured directivity patterns of a representative device on a rigid baffle (solid curves) at 10~kHz and 1~kHz, expressed as normalized SPL. SPL was recorded at varying angles relative to the device while holding the source-to-microphone distance fixed at 30~cm, and each curve is normalized to its maximum value over the measured angular range. Dashed curves show the corresponding theoretical directivities of a flat circular piston predicted by the Rayleigh integral. (e) Acoustic response measured before bending and after 100, 500, and 1000 bending cycles around a 2-cm-diameter cylindrical mandrel. Each cycle consisted of wrapping the device around the mandrel and returning it to a flat configuration. At each condition, three consecutive measurements were acquired at 1~m from 1 to 100~kHz; the curves show the mean, and the shaded regions indicate one standard deviation.

\medskip
\noindent\textbf{Figure 5. Sound perception characterization of the fabric speaker.} (a) Sensitivity as a function of frequency over the audible range (20 Hz – 20 kHz). The solid line represents the mean sensitivity and the shaded region denotes the range across two different sets of measurements. (b) RMS output voltage as a function of pressure at 100~Hz, 500~Hz, 1~kHz, and 10~kHz, demonstrating linear response across all tested frequencies. A 70 dB SPL reference line is indicated; the differing voltage intercepts across frequencies are consistent with the frequency-dependent sensitivity shown in (a). (c) Total harmonic distortion (THD) extracted from FFT analysis, compared against a commercial reference microphone. The device maintains low measured THD across the full frequency range, while the extracted THD of the reference microphone becomes noise-floor-limited at high frequencies under the SPL used here. (d) Signal-to-noise ratio (SNR) across the audible range. The SNR remains above 20 dB throughout, exceeding 40 dB above 1 kHz and reaching a peak of 60 dB at higher frequencies, consistent with the minimized THD observed in (c).

\medskip
\noindent\textbf{Figure 6. Acoustic sensing demonstrations under representative voice-interface and ambient-monitoring scenarios.} (a) Stitched waveforms of spoken digits zero through nine from speaker~2, recorded simultaneously by the device (top, dev mic) and a calibrated GRAS reference microphone (bottom, ref mic). The device captures speech envelopes consistent with the reference channel. (b,c) Log-power spectrograms of the digit ``eight'' recorded by the device (b) and the reference microphone (c), each normalized to its own peak magnitude, displaying similar spectral characteristics. (d) Per-bin difference between the normalized device and reference spectrograms in (b) and (c). Near-zero values across the speech band indicate matched spectral capture, while residual differences localize to the device's low- and high-frequency noise regions. (e,f) Confusion matrices for spoken-digit recognition for speakers~1 and 2, respectively, evaluated under four-fold cross-validation across five random seeds ($N = 1000$ evaluations per speaker). The recognition pipeline uses 13 MFCC features with first- and second-order derivatives and a five-state hidden Markov model trained per digit; accuracies are $90.9\% \pm 2.2\%$ for speaker~1 and $95.6\% \pm 2.4\%$ for speaker~2. (g) Log-power spectrograms of 30~s segments from each of three environmental sound classes relevant to smart-home safety applications: alarm (top), fan (middle), and glass break (bottom). The three classes exhibit distinct spectral signatures. (h) Confusion matrix for three-class environmental sound classification using a random forest classifier on MFCC summary statistics; accuracy is $84.3\% \pm 3.6\%$ under five-fold cross-validation.

\bmhead{Supplementary information}

The Supplementary Information file contains Supplementary Texts 1--5, Figs.~S1--S14, Table~S1, and a description of the supplementary video.

\bmhead{Author contributions}
T.D., J.H.L., V.B. conceived this work. J.H.L. and V.B. supervised the project. T.D. performed device fabrication and characterization. T.D. performed LDV and acoustic measurements with input from M.R. All the authors discussed and analyzed the results. T.D. wrote the manuscript with input from all authors.

\bmhead{Competing interests} The authors declare no competing financial or non-financial interests.

\bmhead{Data availability}
The datasets generated and/or analyzed during the current study are not publicly available due to their relevance to ongoing research and potential patent applications, but are available from the corresponding author on reasonable request.

\bmhead{Code availability}
The codes used during the current study are not publicly available due to their relevance to ongoing research and potential patent applications, but are available from the corresponding author on reasonable request.

\end{document}